\documentclass[reprint,aps,prl,amsmath,amssymb,amsfonts,superscriptaddress,floatfix]{revtex4-2}

\usepackage[utf8]{inputenc}
\usepackage{graphicx}
\usepackage{dcolumn}
\usepackage{bm}
\usepackage{booktabs}
\usepackage{hyperref}
\hypersetup{linkbordercolor={1 1 1},urlbordercolor={1 1 1}} 
\usepackage{xcolor}
\usepackage{orcidlink}

\DeclareRobustCommand{\mc}[1]{#1}
\DeclareRobustCommand{\as}[1]{#1}

\newcommand{\safefig}[2][width=\linewidth]{%
  \IfFileExists{#2}{\includegraphics[#1]{#2}}{\fbox{\parbox{0.9\linewidth}{\centering missing figure file: \texttt{\detokenize{#2}}}}}}

\begin{document}

\title{Hamiltonian-Aware Layout Optimization for 2D-to-1D DMRG Mappings}

\author{Jonnathan Pineda-Jiménez~\orcidlink{0009-0008-8180-3089}}
\affiliation{International School for Advanced Studies (SISSA), Via Bonomea 265, 34136 Trieste, Italy}
\author{Antonello Scardicchio~\orcidlink{0000-0003-0042-229X}}
\affiliation{The Abdus Salam International Centre for Theoretical Physics (ICTP), Strada Costiera 11, 34151 Trieste, Italy}
\affiliation{INFN, Sezione di Trieste, Via Valerio 2, 34127 Trieste, Italy}
\author{Mario Collura~\orcidlink{0000-0003-2615-8140}}
\affiliation{International School for Advanced Studies (SISSA), Via Bonomea 265, 34136 Trieste, Italy}
\affiliation{INFN, Sezione di Trieste, Via Valerio 2, 34127 Trieste, Italy}

\date{\today}

\begin{abstract}
Simulating two-dimensional quantum lattices with matrix product states requires mapping them onto a one-dimensional chain, and the chosen ordering largely decides the cost of the calculation. Existing layouts are either purely geometric, and thus blind to the couplings, or require a preliminary calculation of the state. We introduce a Hamiltonian-aware layout, obtained by weighting the extension of each Pauli string of the Hamiltonian by its coefficient, which is optimized at negligible cost before any state calculation. It adapts automatically to anisotropy and, crucially, to every realization of quenched disorder: on random-bond triangular-lattice cylinders at strong disorder it reaches, at bond dimension $\chi=100$, lower energies than all \as{previously known} layouts do at $\chi=200$, \as{therefore saving considerable time and memory}. Extending the search to entangling Clifford circuits compresses the Hamiltonian further but it makes its ground state harder to represent. \as{We therefore conclude that \emph{operator compression is not state compression}: the Hamiltonian should choose the ordering, and the state the entangling transformation.}
\end{abstract}

\maketitle

\paragraph{Introduction.---}

\begin{figure}[tbp]
    \centering
    \includegraphics[width=\linewidth]{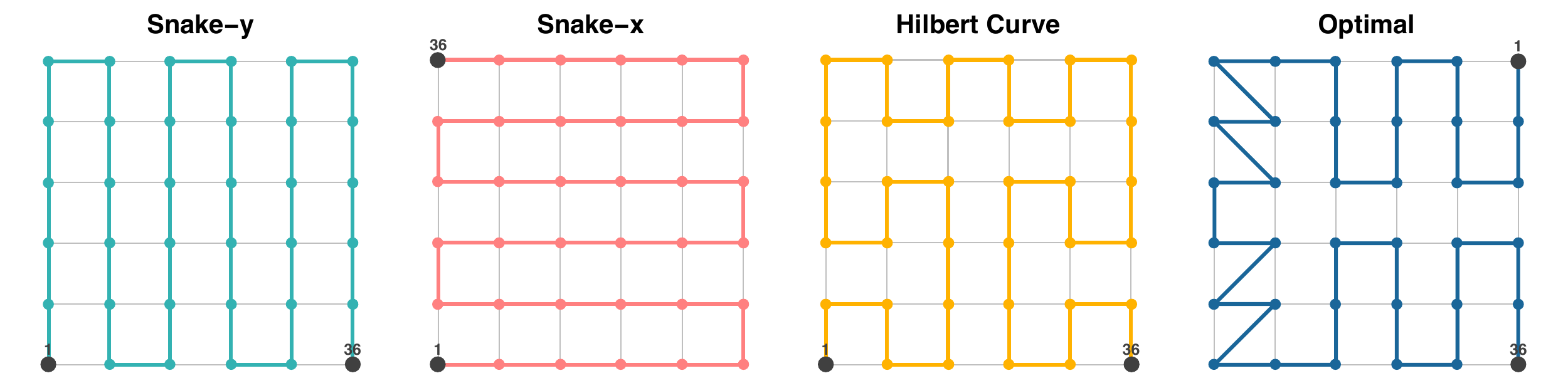}
    \caption{Representative 2D-to-1D mappings: the Snake-$y$ and Snake-$x$ paths, the Hilbert curve, and the layout obtained by minimizing the linear-arrangement cost in the isotropic case \mc{(labeled ``Optimal''), shown on a $6\times6$ square lattice from site 1 to site 36}.}
    \label{fig:layouts}
\end{figure}

Mapping a two-dimensional (2D) quantum lattice onto the one-dimensional (1D) ordering required by matrix-product-state (MPS) methods turns local 2D couplings into long-range interactions along the chain~\cite{LiangPang1994,StoudenmireWhite2012}. The MPS bond dimension $\chi$ needed at fixed accuracy then grows rapidly with the transverse width $L_y$, limiting the performance of DMRG, which is otherwise exceptional in one dimension~\cite{White1992,Schollwock2005,Verstraete2023}. The standard remedy is a favorable ordering, or \emph{layout}, of the sites---an instance of the graph-layout problem, which is NP-hard in general~\cite{DiazPetitSerna2002} and is usually attacked with bandwidth or spectral heuristics~\cite{CuthillMcKee1969,Fiedler1973}. Beyond the simple Snake path, generalized Hilbert curves~\cite{Cataldi2021,Abedi2025} and other fractal orderings~\cite{Bellwood2025} improve DMRG at modest cost. Ref.~\cite{Scardicchio2026} put this program on a quantitative footing: it conjectured that an optimal layout can always be chosen as a Hamiltonian path and introduced the geometric objective $\mathrm{LA}_{1/2}(\varphi)=\sum_{uv\in E}|\varphi(u)-\varphi(v)|^{1/2}$, where $E$ is the edge set of the lattice, a critical case of the minimum linear arrangement problem~\cite{Harper1964,MitchisonDurbin1986}. Its minimization by simulated annealing reproduces, and in some regimes improves upon, Hilbert-curve layouts, reducing for instance the MPS bond dimension required \as{to achieve for example a desired ground state energy accuracy in} the square-lattice Heisenberg antiferromagnet \as{problem} by roughly a factor of two.

\mc{A second family of methods uses information about the state. In quantum chemistry, orbitals are ordered by the mutual information of a preliminary DMRG run, typically through the Fiedler vector of the mutual-information graph, which minimizes a relaxation of $\sum_{ij}I_{ij}(i-j)^2$~\cite{dis-Legeza2003,dis-Rissler2006,dis-Barcza2011,Ali2021}, or by heuristics built on the exchange integrals and genetic optimization~\cite{Moritz2005,WoutersVanNeck2014}. Site orders and tree-tensor-network structures can likewise be optimized from the entanglement of the target state~\cite{Hikihara2023,Hikihara2025,Watanabe2025}, and fermionic mode transformations go beyond orderings altogether~\cite{Krumnow2016,Krumnow2021}. These methods need a state calculation for every Hamiltonian, which becomes the bottleneck when many Hamiltonians must be treated, as in disordered systems.}

\mc{A purely geometric objective, on the other hand, weights every edge of the interaction graph equally: it controls the distance between interacting sites but is blind to their coupling strengths and to the broader freedom offered by Clifford transformations of the Hamiltonian's Pauli operators. We address both points. First, we replace the geometric objective by a Hamiltonian-weighted one built from the \emph{extension} and \emph{mass} of each Pauli string. Optimized over the permutation (SWAP) subgroup, it yields layouts that respond directly to coupling anisotropy and to bond disorder, without any state calculation. A permutation leaves the physical state and its correlations unchanged, but changes which bipartitions are encountered along the MPS chain, and hence the entanglement that DMRG must represent. Second, we ask whether conjugating the Hamiltonian with genuinely entangling Clifford circuits, $\hat H\mapsto C\hat H C^\dagger$, built here from CNOT gates, helps further. This enlarged search reduces the MPO complexity of the Hamiltonian, but in our test it yields a higher variational energy after a fixed number of DMRG sweeps, because an operator-only objective does not control the entanglement of the transformed ground state $C|\psi_0\rangle$. Clifford-based approaches that succeed use information on the target state~\cite{BrownCliffordiQCC2025,BrownQCliff2026,ParellaDilme2024,qian2024augmenting,QianCAMPS2024,Fu2025CADMRG,Timsina2026}.}

Quenched bond disorder is the setting in which Hamiltonian awareness matters most. Disorder is unavoidable in frustrated magnets, including the triangular-lattice quantum spin liquid candidates YbMgGaO$_4$ and YbZnGaO$_4$, where it has fueled a debate on whether the observed spin-liquid-like spectra reflect an intrinsic spin liquid or a disorder-driven look-alike~\cite{dis-Zhu2017,dis-Kimchi2018,dis-Ma2018}. Numerical studies of random-bond Heisenberg models on the triangular, kagome and honeycomb lattices find, at strong randomness, phases without magnetic or spin-glass order~\cite{dis-Watanabe2014,dis-Kawamura2014,dis-Shimokawa2015,dis-Uematsu2017,dis-Wu2019,dis-Liu2018}, and the $J_1$--$J_2$ model with bond disorder has been used to study the interplay of frustration and randomness~\cite{dis-Wu2019,dis-Shimokawa2025}. Such studies need large two-dimensional systems averaged over many disorder realizations. DMRG on cylinders is the established tool for the clean problem~\cite{dis-Yan2011,dis-Depenbrock2012,dis-Jiang2012,dis-ZhuWhite2015,dis-Hu2015}, but with disorder every realization is a different Hamiltonian, and the statistics are limited by the DMRG cost per sample: Ref.~\cite{dis-Wu2019}, for instance, averages over 15 samples on its cylinders, and over 20 to 2000 samples in torus calculations depending on the system size.

Disorder exposes the limits of graph-only layouts. A geometric cost depends solely on which sites interact, so it returns the same ordering for every realization and every disorder strength. Yet in a random-bond magnet the couplings crossing a given cut differ by large factors---for $J(1+\Delta\mc{\eta})$ with $\mc{\eta}\in[-1,1]$ uniform~\cite{dis-Wu2019} they span $[0,2J]$ at the maximal $\Delta=1$---and the price of stretching a bond along the chain depends on its strength. A weak bond can be placed far away at little cost, whereas a strong bond generates entanglement across every cut it spans. This is the picture of strong-disorder renormalization~\cite{dis-MaDasguptaHu1979,dis-Fisher1994,Motrunich2000,dis-Lin2003,IgloiMonthus2005}, in which the strongest bonds are decimated first and form local singlets while weak bonds matter only at later scales. It suggests keeping strongly coupled clusters contiguous and reserving the long jumps for weak bonds, realization by realization. The coupling-weighted extension of Eq.~\eqref{eq:layoutcost}\mc{, introduced below,} encodes precisely this trade-off. \mc{Its annealing takes} about $22$~s per realization (the mean over our $500$ samples, including compilation time; \mc{the DMRG runs of the four layouts take about $100$~min per realization}) and \mc{requires} no preliminary state calculation\mc{, unlike the state-based orderings discussed above}. We stress that the correspondence between coupling strength and entanglement is only approximate in two dimensions---nearest-neighbor singlets are only weakly correlated with the strength of their bond in the random-singlet phase of the triangular lattice~\cite{dis-Shimokawa2025}---so the weighted cost is a cheap Hamiltonian-level proxy whose value we assess directly through DMRG performance.

The same reasoning applies beyond spin liquids. Random-bond and random-field spin models, quantum spin glasses~\cite{dis-Viteritti2025,Scardicchio2026} and many-body localization~\cite{dis-Sierant2025} all involve large ensembles of Hamiltonians on 2D graphs whose couplings vary broadly in magnitude, and a coupling-blind layout cannot adapt to any of them. The approach also has a clear limit: it sees only coupling magnitudes. For bimodal $\pm J$ disorder, all magnitudes coincide and the weighted cost reduces to the geometric one; signs and frustration are invisible to it (see the Conclusion).

\mc{To quantify operator locality, we write $\hat H=\sum_\gamma c_\gamma P_\gamma$ and characterize every Pauli string by its \emph{extension} $\xi(P)$, the distance along the 1D ordering between the first and last sites on which $P$ acts nontrivially, and by its \emph{mass} $m(P)$, the number of nonidentity factors. These are the static analogues of the operator length and weight used to describe operator spreading and in Pauli-propagation simulations~\cite{NahumVijayHaah2018,vonKeyserlingk2018,Xu2019,Schuster2023,Rudolph2026}, and their distributions can be evaluated exactly within an MPO representation with the recursion of Ref.~\cite{PinedaJimenez2026}. Rather than following an operator in time, we search the Clifford orbit of a static Hamiltonian for a lower support-based cost and test whether this also lowers its operator entanglement and DMRG cost. The Pauli coefficients thus define a locality objective for the Hamiltonian, not a nonstabilizerness measure of a state as in the stabilizer-entropy literature~\cite{leone2022stabilizer,haugpiroli2023quantifying,haugpiroli2023stabilizer,lamicollura2023,tarabunga2023manybody,tarabunga2024nonstabilizerness,frau2024nonstabilizerness,tirrito2024quantifying,turkeshi2025pauli}.}

\textit{Extension and mass.---}
For a nonidentity Pauli string $P$, let $i_{\min}$ and $i_{\max}$ denote the first and last sites on which it acts nontrivially. We define
$\xi(P)=i_{\max}-i_{\min}$ and
$m(P)=\sum_i(1-\delta_{P_i,I})$; for the identity string, we set $\xi(I)=m(I)=0$.
The extension measures the range of a Pauli string's support along the chosen ordering, whereas the mass measures its intrinsic Pauli weight. Their coupling-weighted distributions are
\begin{equation}
\begin{aligned}
    \Pr(\xi) &= \frac{1}{\mathcal N}
    \mc{\sum_{\gamma:\,\xi(P_\gamma)=\xi}|c_\gamma|^2},
    \\
    \Pr(m) &= \frac{1}{\mathcal N}
    \mc{\sum_{\gamma:\,m(P_\gamma)=m}|c_\gamma|^2},
\end{aligned}
\label{eq:distributions}
\end{equation}
with \mc{$\mathcal N=\sum_\gamma |c_\gamma|^2$}. A successful layout optimization shifts $\Pr(\xi)$ towards shorter ranges. By contrast, $\Pr(m)$ is exactly invariant under site permutations and under single-qubit Clifford gates; it becomes a nontrivial diagnostic only when entangling Clifford transformations are allowed.


\textit{Operator entanglement entropy.---}
Vectorizing and normalizing the Hamiltonian gives the Liouville-space state
$|H\rangle_{\mathrm{op}}=\mathrm{vec}(\hat H)/\|\hat H\|_{\mathrm F}$.
Its Schmidt decomposition across a chain bipartition,
$|H\rangle_{\mathrm{op}}=\sum_i\lambda_i|\mu_i\rangle_A\otimes|\nu_i\rangle_B$, with $\sum_i\lambda_i^2=1$, defines the R\'enyi operator entropies\mc{~\cite{Zanardi2001,ProsenPizorn2007}}
\begin{equation}
    S_{\mathrm{op}}^{(n)}=
    \frac{1}{1-n}\log\!\left(\sum_i\lambda_i^{2n}\right).
\end{equation}
The limit $n\to0$ gives \mc{$\log D_b$, where $D_b$ is the operator Schmidt rank across the cut $b$ between sites $b$ and $b+1$ ($b=1,\dots,N-1$), that is, the minimum exact MPO bond dimension there. We call $\sum_b D_b$ the integrated MPO bond dimension, and reserve $\chi$ for the MPS bond dimension}. Lower operator entropies, particularly at small $n$, can therefore indicate a more compact MPO representation, although support extension, operator Schmidt spectra, and exact MPO bond dimension are not equivalent quantities. They do not, however, determine the entanglement of the Hamiltonian's ground state, which is the quantity directly controlling the MPS complexity of DMRG.

\textit{Local Clifford invariance.---}
Before searching the Clifford orbit of $\hat H$, it is useful to identify transformations that cannot affect a support-based objective. In the symplectic representation of a Pauli string, the single-qubit Hadamard and phase gates act as
$H_i:(x_i,z_i)\mapsto(z_i,x_i)$ and
$S_i:(x_i,z_i)\mapsto(x_i,z_i\oplus x_i)$.
Both transformations preserve whether site $i$ carries the identity. Consequently, they leave the support of every Pauli string unchanged and preserve $\xi(P)$, $m(P)$, and any cost constructed solely from these quantities. This is an exact invariance, not merely a local optimum: no sequence of single-qubit Clifford gates can improve the present objective for any Hamiltonian. Nontrivial changes can arise only from permutations, which modify extension but not mass, or from entangling Clifford gates such as CNOT and CZ, which can modify both.

\textit{Layout and Clifford optimization.---} Following Ref.~\cite{Scardicchio2026}, a layout $\varphi$ may be optimized through the geometric cost $\mathcal C_{\mathrm{geom}}[\varphi]=\sum_{\langle i,j\rangle}|\varphi(i)-\varphi(j)|^\alpha-(N-1)$, where $\alpha=1/2$ is the choice of Ref.~\cite{Scardicchio2026}. For equal-strength two-site nearest-neighbor terms, the extension of each nontrivial Pauli string coincides with the distance between the corresponding interacting sites. \mc{The geometric cost is therefore, up to normalization and an additive constant, the $\alpha$-th moment of the extension distribution of an interaction graph with uniform couplings.} Our formulation generalizes this construction by retaining the Hamiltonian coefficients and allowing arbitrary Pauli supports. Under a Clifford transformation $C$, each term becomes $P_\gamma(C)=CP_\gamma C^\dagger$. For exponents $\alpha,\beta>0$, we define the Hamiltonian-weighted cost
\begin{equation}
    \mathcal C_{\alpha,\beta}[C]
    =\sum_\gamma |c_\gamma|^2
    \left[\xi\bigl(P_\gamma(C)\bigr)^\alpha
    +m\bigl(P_\gamma(C)\bigr)^\beta\right].
    \label{eq:cost}
\end{equation}
We minimize Eq.~\eqref{eq:cost} by simulated annealing in the binary symplectic representation of the Hamiltonian. When candidate moves are restricted to SWAPs, the mass term is constant, and the optimization is governed entirely by the coupling-weighted extension
\begin{equation}
    \mathcal C_{\alpha}^{\mathrm{lay}}[\varphi]
    =\sum_\gamma |c_\gamma|^2
    \xi_\varphi(P_\gamma)^\alpha,
    \label{eq:layoutcost}
\end{equation}
where $\xi_\varphi$ is evaluated in the ordering $\varphi$.
\mc{The resulting SWAP-optimized layout is Hamiltonian-aware: it keeps strongly coupled sites close along the chain instead of treating all edges equally, and it is specific to each Hamiltonian rather than a universal, geometry-only ordering. For two-site terms Eq.~\eqref{eq:layoutcost} is a weighted linear arrangement, the lattice counterpart of the orbital-ordering objectives of quantum chemistry~\cite{dis-Barcza2011,WoutersVanNeck2014}, with weights taken from the Hamiltonian instead of a state and a sublinear exponent.}

Two properties of Eq.~\eqref{eq:layoutcost} matter for what follows. First, we optimize over all permutations and do not restrict the search to Hamiltonian paths as in Ref.~\cite{Scardicchio2026}: with \mc{nonuniform} weights there is no reason for the optimum to be a path, since a weak bond can be stretched at small cost. Second, the coefficients enter only as weights, so Eq.~\eqref{eq:layoutcost} applies unchanged to every member of a disorder ensemble, with the annealing repeated for each realization; for two-site terms a proposed swap changes the cost only through the bonds of the two exchanged sites, so each move is cheap. For uniform coefficient magnitudes Eq.~\eqref{eq:layoutcost} reduces to the geometric cost \mc{up to a constant factor and an additive constant}.

\paragraph{Results and discussion.---}
\mc{We first consider the clean square-lattice XXZ model with $N=100$ sites and open boundary conditions
.}

\begin{figure}[tbp]
    \centering
    \includegraphics[width=1.0\linewidth]{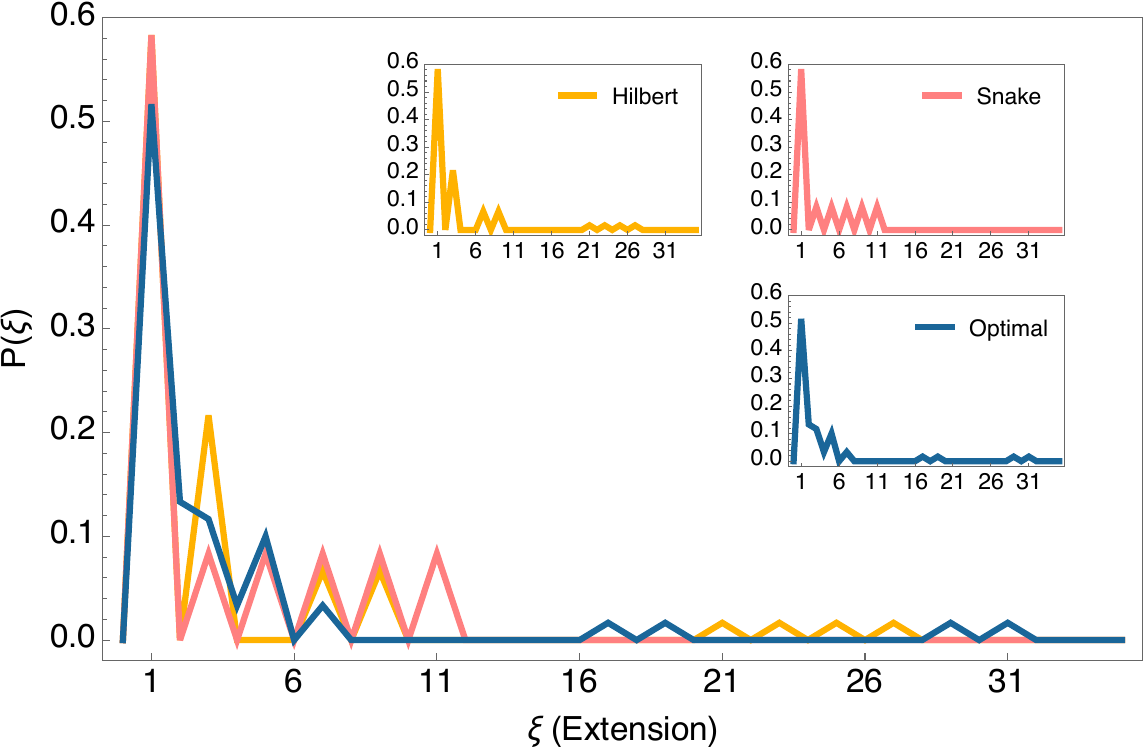}
    \caption{Coupling-weighted extension distributions for the Snake, Hilbert, and SWAP-optimized \mc{(labeled ``Optimal'')} layouts\mc{; the insets show each distribution separately}. The distributions are normalized according to Eq.~\eqref{eq:distributions}, with the identity contribution excluded.}
    \label{fig:prob_extension}
\end{figure}

All layouts display a dominant peak at $\xi=1$, with probability approximately $0.5$--$0.6$. The Snake layout, however, retains a pronounced sawtooth tail of intermediate-range terms up to $\xi=11$, whereas the SWAP-optimized distribution \mc{concentrates nearly all its weight at $\xi\le7$ and keeps only a few weak terms at long range ($\xi=17$--$31$), comparable to the long-range tail of the Hilbert curve ($\xi=21$--$27$)} (Fig.~\ref{fig:prob_extension}). The Hamiltonian-weighted search therefore localizes \mc{the bulk of the coupling weight} more effectively than the fixed geometric orderings\mc{, trading the intermediate-range tail for a few long jumps, which a sublinear locality exponent penalizes only mildly}. Consistently, the extension cost $\mathcal C_{\alpha}^{\mathrm{lay}}/N$ \mc{is smallest for the SWAP-optimized layout for $\alpha\lesssim0.85$, while close to $\alpha=1$ the Snake becomes marginally lower; the advantage over the Hilbert curve grows as $\alpha\to1$ (Supplemental Material, Fig.~\ref{fig:s_clean}). In the following numerical experiments, if not explicitly stated differently, we fix $\alpha =1/2$.}

\begin{figure}[tbp]
    \centering
    \includegraphics[width=1.0\linewidth]{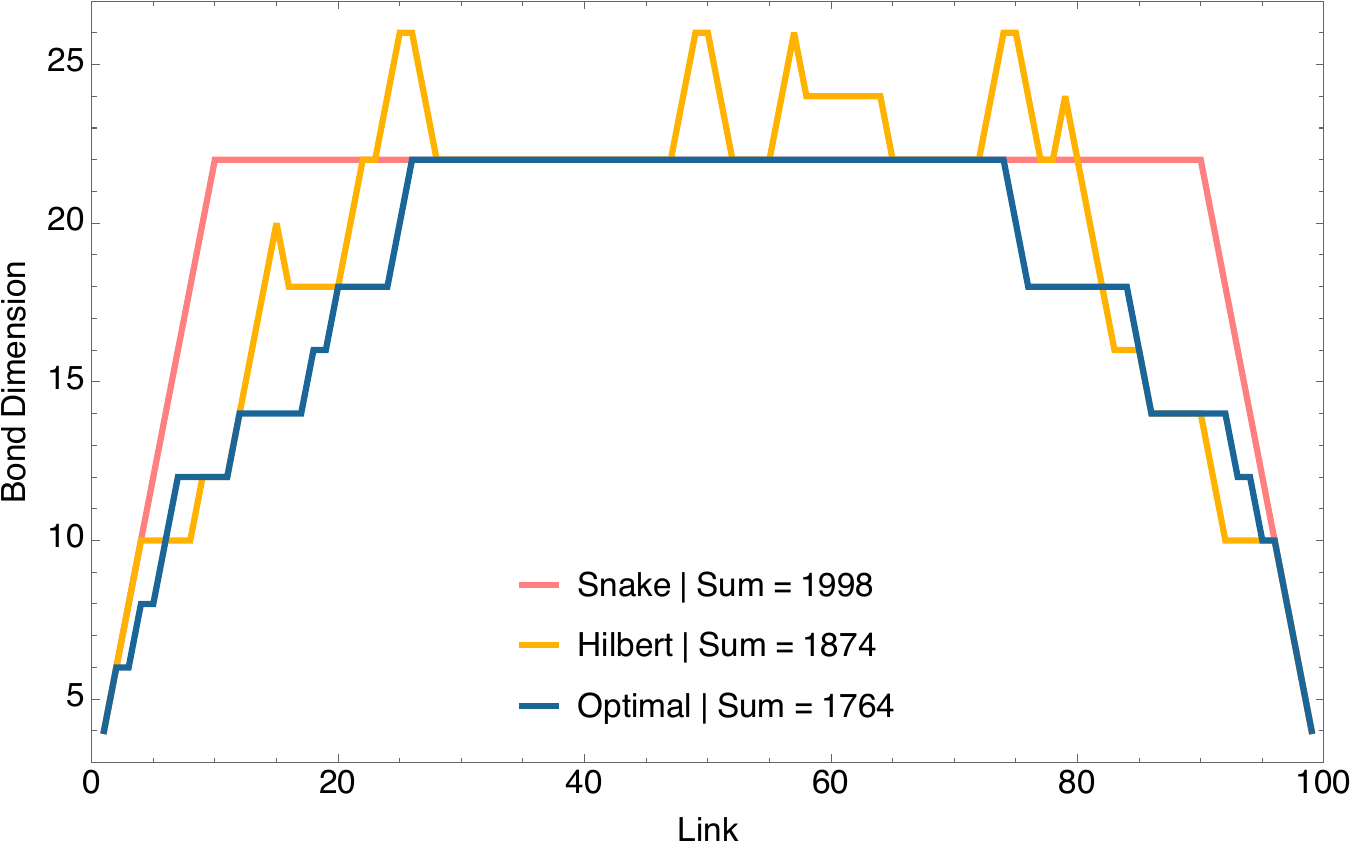}
    \caption{Exact MPO bond-dimension profile \mc{$D_b$} across the $N=100$-site chain for the Snake (\mc{$\sum_b D_b=1998$}), Hilbert (\mc{$\sum_b D_b=1874$}), and SWAP-optimized \mc{(``Optimal'')} (\mc{$\sum_b D_b=1764$}) layouts.}
    \label{fig:mpo_bond_dimension}
\end{figure}

The reduction in long-range support is reflected in a smaller exact MPO bond-dimension profile for the tested Hamiltonian (Fig.~\ref{fig:mpo_bond_dimension}). The Snake layout develops an extended plateau at \mc{$D_b=22$} through most of the bulk, reflecting a nearly uniform number of long-range terms crossing the corresponding cuts. The Hilbert curve removes this plateau but produces sharp peaks up to \mc{$D_b=26$} where the fractal path connects distant regions of the 2D lattice. The SWAP-optimized layout suppresses both features: its maximum remains \mc{$D_b=22$}, while \mc{$D_b$} stays below the bulk average over broad portions of the chain, yielding the smallest integrated value. The integrated R\'enyi operator entropy is likewise minimized by the SWAP-optimized layout at low R\'enyi index ($n\lesssim0.85$), where the full operator Schmidt spectrum matters most \mc{(Supplemental Material, Fig.~\ref{fig:s_clean})}. At larger $n$ the curves cross, showing that the dominant Schmidt weights of the Snake representation are more concentrated even though its \mc{operator Schmidt ranks are} larger.

\textit{A controlled test: spatial anisotropy.---}
As a control with a known answer, we \mc{consider} a square-lattice XXZ model with spatially anisotropic couplings, interpolating between two quasi-1D limits (Supplemental Material, Fig.~\ref{fig:anisotropy}). The SWAP-optimized layout, recomputed for each value of the anisotropy \mc{without being told the dominant direction, is always close to the best Snake orientation and below both the geometric layout and the misaligned Snake; only in the decoupled-chain limits does the aligned Snake, which then follows the chains, remain slightly lower}.

\textit{Bond disorder on the triangular cylinder.---}
We consider the spin-$1/2$ Heisenberg model with random nearest-neighbor bonds,
\begin{equation}
    \hat H = J\sum_{\langle ij\rangle}\bigl(1+\Delta\,\mc{\eta_{ij}}\bigr)\,\mathbf S_i\!\cdot\!\mathbf S_j,
    \qquad \mc{\eta_{ij}}\in[-1,1]\ \text{uniform},
    \label{eq:disorder}
\end{equation}
which is Eq.~(1) of Ref.~\cite{dis-Wu2019} with $J_2=0$, on a triangular-lattice cylinder of $12\times12$ sites, open along $x$ and periodic along $y$. For $\Delta=1$ this is the random-singlet parameter set $(J_1,J_2,\Delta)=(1,0,1)$ of Ref.~\cite{dis-Shimokawa2025}. The \mc{$120^\circ$} N\'eel order of the clean model is reported to disappear at $\Delta\approx0.6$~\cite{dis-Watanabe2014,dis-Wu2019}, so the grid $\Delta\in\{0,0.2,0.4,0.6,0.8,1\}$ spans both regimes (the cylinder is finite and we make no claim about the phase boundary). For each $\Delta>0$ we draw $100$ independent samples, with the same \mc{$\eta_{ij}$} used at every $\Delta$ for a given sample, so that comparisons are paired; \mc{for the clean point $\Delta=0$, which has no random couplings, we use five annealing seeds instead}.

\begin{figure}[tbp]
    \centering
    \includegraphics[width=1.0\linewidth]{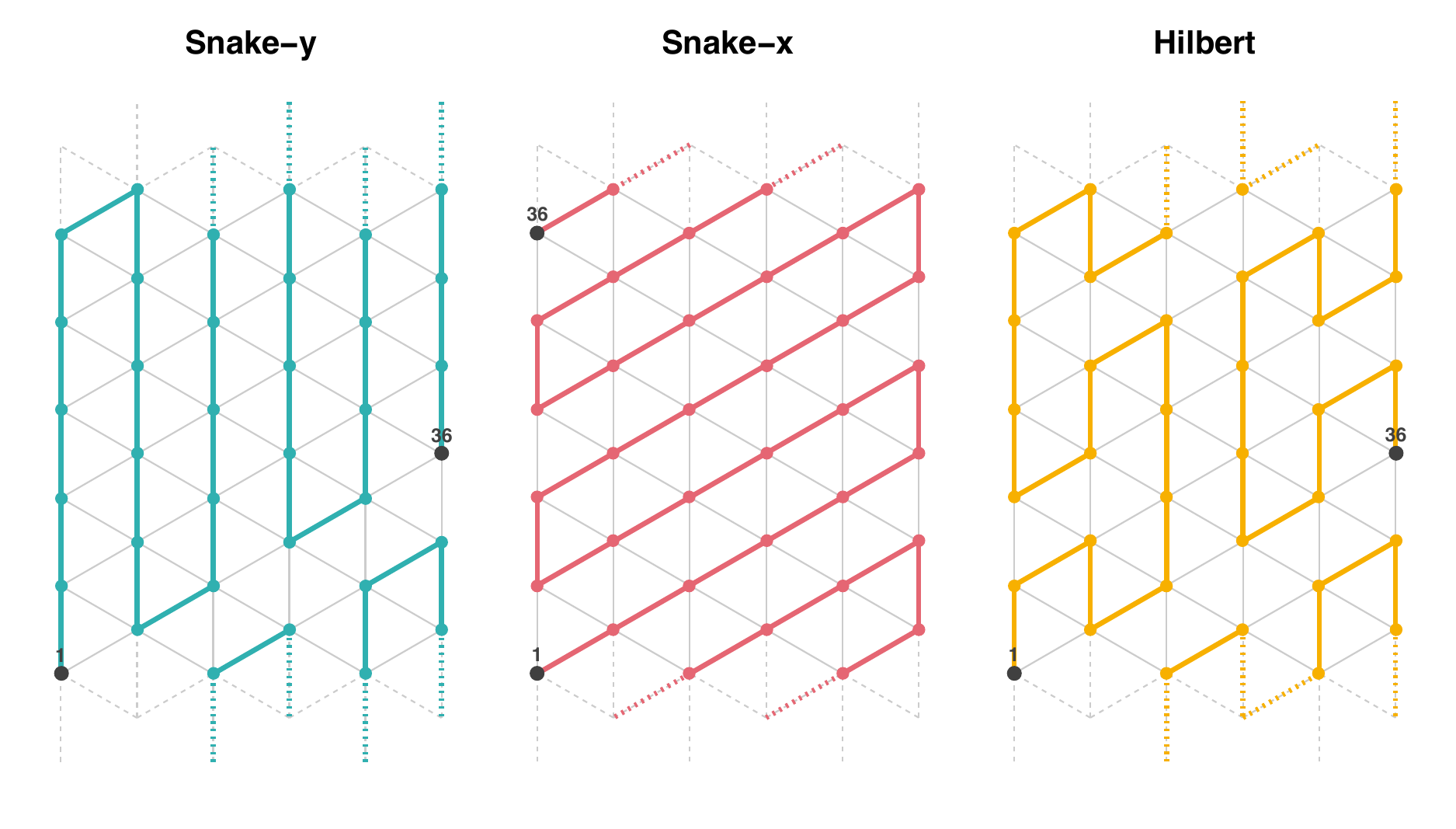}
    \caption{Snake-$y$, Snake-$x$ and Hilbert layouts on a triangular-lattice cylinder, from site 1 to site $N$\mc{, shown for clarity on a $6\times6$ cylinder (the calculations use $12\times12$); the Snake layout of the text is Snake-$y$}. Sites are drawn at their lattice positions, with the stagger of successive columns folded around the circumference. Gray lines are nearest-neighbor bonds; dashed lines and dotted path segments cross the periodic boundary of the cylinder.}
    \label{fig:trilayouts}
\end{figure}

We compare four layouts of the same Hamiltonian: the Snake ordering, which winds around the periodic direction $y$ within each column, reverses its direction from one column to the next and advances along $x$; a generalized Hilbert curve on the $L_x\times L_y$ grid, in which the periodic bonds simply become long-range (Fig.~\ref{fig:trilayouts}); a geometric layout, obtained by annealing the unweighted cost $\sum_{\langle ij\rangle}|\varphi(i)-\varphi(j)|^{1/2}$ of Ref.~\cite{Scardicchio2026} over all permutations, starting from the Snake (unlike Ref.~\cite{Scardicchio2026}, the search is not restricted to Hamiltonian paths, so the geometric and the Hamiltonian-aware layouts below are general permutations); and the Hamiltonian-aware layout, obtained by annealing Eq.~\eqref{eq:layoutcost} with $\alpha=1/2$ and $|c|^2$ weights, taking the better of two runs started from the Snake and from the geometric layout, followed by a low-temperature refinement. The Hamiltonian, the initial product state and all DMRG settings are identical across layouts. We use the two-site DMRG of ITensor~\cite{dis-ITensor2022} with $U(1)$ spin conservation and a truncation cutoff of $10^{-12}$, with maximum bond dimensions $\chi=25,50,100,200$ used in succession, each stage starting from the previous state and stopped when the energy changes by less than $10^{-4}$ in two consecutive sweeps, or after $100$ sweeps. Only $29$ of the $8000$ stages of the disordered runs reached this cap, $21$ of them for the Snake. For every sample, layout and $\chi$ we record the energy, the discarded weight summed over bonds, the number of sweeps and the wall-clock time. Because $U(1)$ bond dimensions count states rather than multiplets, our $\chi$ is not directly comparable with the $SU(2)$ values of Ref.~\cite{dis-Wu2019}. All statements below are at fixed $\chi$; the energies are far from converged in $\chi$.

\begin{figure*}[t]
    \centering
    \safefig[width=\linewidth]{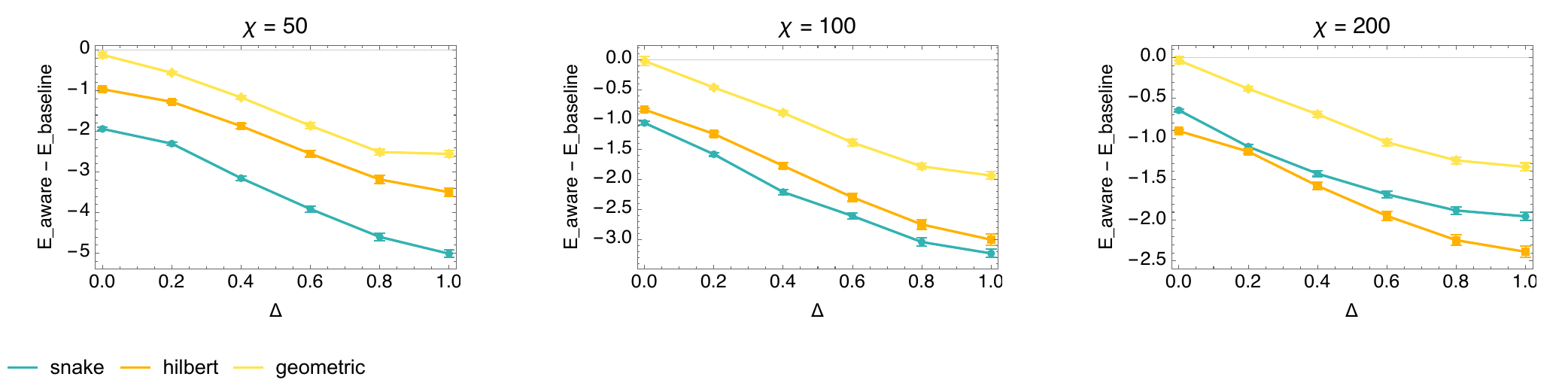}
    \caption{Paired energy difference between the Hamiltonian-aware layout and each baseline at fixed bond dimension, $\chi=50,100,200$, as a function of the disorder strength $\Delta$ of Eq.~\eqref{eq:disorder} ($12\times12$ triangular cylinder; mean $\pm$ standard error over 100 samples for $\Delta>0$ and over 5 annealing seeds at $\Delta=0$). Negative values mean that the aware layout has the lower energy. At $\Delta=0$ it coincides with the geometric layout within errors.}
    \label{fig:gap}
\end{figure*}

The Hamiltonian-aware layout reaches a lower energy than every baseline in almost every sample. It wins $100$ of $100$ paired comparisons against the Snake and the Hilbert curve at every $\chi$ for all $\Delta\ge0.2$, and against the geometric layout for all $\Delta\ge0.6$ ($91$ to $99$ of $100$ at $\Delta=0.2$ and $0.4$). The comparison with the geometric layout isolates the effect of the weights, since the two come from the same optimizer with and without the coefficients. \mc{Energies are in units of $J$.} At $\Delta=0$ the paired energy difference \mc{with respect to the geometric layout} vanishes within errors ($-0.03\pm0.05$ at $\chi=200$), and it grows with the disorder: at $\chi=100$ it is $-0.46\pm0.03$, $-0.89\pm0.04$, $-1.38\pm0.05$, $-1.78\pm0.05$ and $-1.93\pm0.06$ for $\Delta=0.2,\dots,1$, roughly linearly up to $\Delta=0.8$ and more slowly beyond (Fig.~\ref{fig:gap}). The gaps shrink with $\chi$, from $-3.18\pm0.10$ at $\chi=25$ to $-1.34\pm0.05$ at $\chi=200$ for $\Delta=1$, but remain of order one. Against the Snake and the Hilbert curve they are larger ($-1.95\pm0.05$ and $-2.39\pm0.07$ at $\Delta=1$, $\chi=200$). Even for uniform couplings the optimized layout beats the fixed curves (by about $0.9$ against the Hilbert curve at every $\chi$), as in Ref.~\cite{Scardicchio2026}.

In terms of cost, the aware layout at $\chi=100$ has a lower energy than \mc{the Snake and the Hilbert curve} at $\chi=200$ for all $\Delta\ge0.4$\mc{, and than the geometric layout for all $\Delta\ge0.6$}: the paired differences are $-0.82\pm0.04$ and $-0.97\pm0.05$ against the Snake and the Hilbert curve at $\Delta=0.4$, and $-1.48\pm0.05$ and $-1.91\pm0.07$ at $\Delta=1$. Against the geometric layout the difference is a tie at $\Delta=0.4$ ($-0.09\pm0.04$) and clear for $\Delta\ge0.6$ ($-0.48\pm0.05$ to $-0.87\pm0.05$). This \mc{requires only} $22$ to $34\%$ of the cumulative DMRG time of the baselines. At $\Delta=1$ already $\chi=50$ beats all three baselines at $\chi=200$ ($-0.88\pm0.06$, $-1.32\pm0.08$ \mc{and} $-0.28\pm0.06$ \mc{against the Snake, Hilbert and geometric layouts, respectively}) with about $10\%$ of their time (Fig.~\ref{fig:pareto1}; all disorder strengths are in the Supplemental Material, Fig.~\ref{fig:pareto}). Times are wall-clock on $28$ threads and exclude the annealing and the variance evaluation. At equal $\chi\ge50$ the cumulative time of the aware layout is $0.67$ to $0.82$ of the Snake's and $0.79$ to $0.94$ of the Hilbert curve's, and within $10\%$ of the geometric layout's ($0.91$ to $1.09$), with $6$ to $22$ fewer sweeps than the Snake. Its integrated discarded weight is $0.33$ to $0.54$ of the Snake's and $0.57$ to $0.81$ of the Hilbert curve's, but $0.75$ to $1.01$ of the geometric layout's: the energy gain over the geometric layout is not accompanied by a comparable reduction of the total discarded weight. Further plots of the energy, the discarded weight and the time per sweep against $\chi$ are in the Supplemental Material (Figs.~\ref{fig:pareto}, \ref{fig:s_energy}, \ref{fig:s_truncratio} and~\ref{fig:s_tps}).

\begin{figure}[tbp]
    \centering
    \safefig[width=\linewidth]{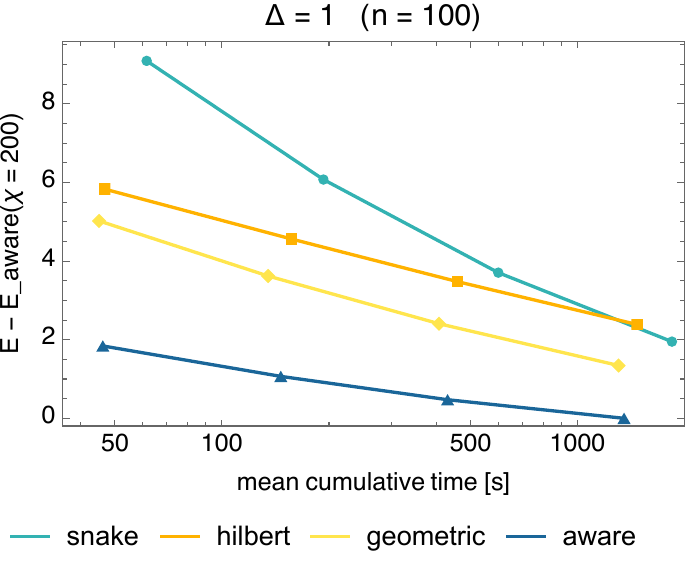}
    \caption{Mean energy relative to the aware layout at $\chi=200$ versus mean cumulative DMRG time (wall clock, 28 threads) at $\Delta=1$ ($n=100$). The four points of each curve are $\chi=25,50,100,200$ from left to right. All disorder strengths are shown in the Supplemental Material (Fig.~\ref{fig:pareto}).}
    \label{fig:pareto1}
\end{figure}

\begin{figure}[tbp]
    \centering
    \safefig[width=\linewidth]{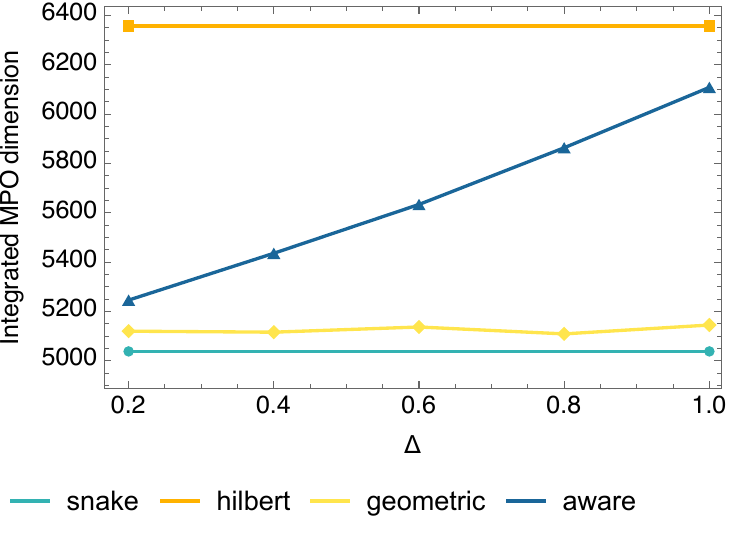}
    \caption{Integrated exact MPO bond dimension \mc{$\sum_b D_b$} of the four layouts versus the disorder strength $\Delta$ (mean over 100 samples; the Snake and Hilbert values do not depend on the couplings).}
    \label{fig:mpo}
\end{figure}

\textit{Operator versus state compression \mc{under disorder}.---}
For generic random couplings the exact MPO bond dimension of Eq.~\eqref{eq:disorder} across a cut is determined by which bonds cross it, not by their strengths: for the Heisenberg interaction it equals \mc{$D_b=2+3r$}, with $r$ the rank of the matrix of couplings across the cut\mc{, as in optimal MPO constructions~\cite{Hubig2017,Chan2016,Ren2020}} (we checked this at all $143$ cuts of the exact MPO built with ITensor, for the four layouts of five realizations at $\Delta=1$ and two at $\Delta=0$ of the $12\times12$ cylinder). A layout that places weak bonds at long range therefore saves nothing at the level of the exact MPO, since those bonds still count. Accordingly, the integrated MPO \mc{bond dimension $\sum_b D_b$} of the Hamiltonian-aware layout is not smaller than that of the Snake. Averaged over 100 realizations it grows with the disorder strength, from $5246$ at $\Delta=0.2$ to $6109$ at $\Delta=1$, that is from $4\%$ to $21\%$ above the Snake ($5038$) and from $2\%$ to $19\%$ above the geometric layout ($\approx5100$, independent of $\Delta$), approaching the Hilbert curve ($6358$). Over the same range its energy advantage over the geometric layout at $\chi=100$ grows from $0.46$ to $1.93$ (Fig.~\ref{fig:mpo}, to be compared with Fig.~\ref{fig:gap}). More disorder thus buys a larger energy gain at the price of a larger MPO, \mc{while} the discarded weight of the aware layout is lower than that of the Snake and the Hilbert curve and comparable to or lower than that of the geometric one. The weighted cost therefore does not act by compressing the operator. To see what it does, we combined, for each cut $b$ of the chain, the discarded weight $\epsilon_b$ at $\chi=200$ with the coupling content $W_b$ of the cut, the sum of $|c|^2$ over the bonds that cross it ($40$ samples at each of $\Delta=0.6$ and $1$). Relative to the geometric layout, the aware layout discards $17\%$ and $24\%$ less weight in total, and the mean coupling content of its cuts is lower by $25\%$ and $38\%$ at $\Delta=0.6$ and $1$. \mc{The mean coupling content} is almost independent of $\Delta$ for the aware layout, whereas for the other layouts it grows by about $19\%$ between the two values, like \mc{the mean squared coupling, $J^2(1+\Delta^2/3)$}. The truncation is not shifted towards lighter cuts: the coupling content of the cuts where the weight is discarded, relative to the average cut, is $1.16$ for the aware and $1.17$ for the geometric layout at $\Delta=0.6$ ($1.23$ and $1.22$ at $\Delta=1$). The sample-by-sample energy gain over the geometric layout correlates only moderately with the difference in discarded weight (Pearson \mc{correlation coefficients} $0.22$ and $0.16$ at $\Delta=0.6$ and $1$), and somewhat better when \mc{each $\epsilon_b$} is weighted by $W_b$ ($0.28$ and $0.31$). The advantage is therefore consistent with placing less coupling weight across the cuts, not with a redistribution of the truncation between them. \mc{This anticipates, for permutations, the lesson that the CNOT test below draws for entangling Clifford gates}: \mc{\emph{operator compression is not state compression}}.

\begin{table}[tbp]
\centering
\caption{DMRG energy after five sweeps for the baseline Snake-$x$ representation and for the CNOT-transformed Hamiltonian obtained by minimizing Eq.~\eqref{eq:cost} starting from that layout. The entangling Clifford transformation reduces the integrated MPO bond dimension but yields a substantially higher variational energy under this fixed-sweep comparison.}
\label{tab:cnot}
\begin{tabular}{lcc}
\toprule
 & \mc{$\sum_b D_b$} (MPO) & $E$ (sweep 5) \\
\midrule
Snake-$x$        & 2898 & $-281.456$ \\
Snake-$x$ + CNOT & 2843 & $-274.212$ \\
\bottomrule
\end{tabular}
\end{table}

\textit{Entangling Clifford gates: operator compression is not enough.---} The SWAP search exploits only a reordering of tensor factors. To test whether a direct Clifford manipulation of the Hamiltonian can do better, we enlarged the simulated-annealing move set to include CNOT gates and minimized the same support-based cost\mc{, Eq.~\eqref{eq:cost}, starting from the Snake-$x$ layout of the isotropic square-lattice XXZ model}. This reduces the MPO complexity of the Hamiltonian \mc{slightly further}: the integrated MPO bond dimension decreases from $2898$ to $2843$ (Table~\ref{tab:cnot}). Nevertheless, under the fixed five-sweep comparison, the transformed Hamiltonian yields a substantially higher variational energy, $E=-274.212$, than the untransformed Snake-$x$ representation, $E=-281.456$. \mc{This result concerns the variational energy at the specified sweep count and makes no statement about asymptotic convergence rates.} A smaller Hamiltonian MPO is therefore not, by itself, a reliable predictor of an easier ground-state MPS representation.

\mc{The distinction is structural. A permutation only relabels the tensor factors and changes the sequence of bipartitions; the state and its correlations are unchanged. A CNOT circuit instead maps the ground state to $C|\psi_0\rangle$ and redistributes entanglement among the fixed tensor factors. Minimizing $\mathcal C_{\alpha,\beta}[C]$ constrains only the Pauli support of $C\hat H C^\dagger$, not the Schmidt spectra or the correlations of $C|\psi_0\rangle$, so an entangling Clifford circuit selected in this way has no reason to disentangle the target state and can make its MPS more demanding while simplifying the MPO.}

\mc{This failure mode is consistent with the approaches that use entangling Clifford circuits successfully, all of which rely on a state-sensitive guide. Clifford-iQCC and Q-Cliff~\cite{BrownCliffordiQCC2025,BrownQCliff2026} rank candidate transformations by their energy-lowering action on a reference state, and Ref.~\cite{ParellaDilme2024} builds entanglement-reducing fermion-to-qubit mappings from the amplitudes of a cheap coupled-cluster calculation. Clifford-augmented tensor-network methods interleave Clifford disentangling with the variational optimization, so that each transformation is informed by the evolving wave function~\cite{qian2024augmenting,QianCAMPS2024,Fu2025CADMRG,mello2024hybrid,Mello2025TDVP,lami2025quantum,MasotLlima2024,Frau2025CFT}, and Clifford transformations optimized directly for the variational energy reduce the bond dimension required for the two-dimensional Ising model by up to a factor of $40$~\cite{Timsina2026}. Together with our results, these methods suggest a practical division of labor: Hamiltonian-only information can guide the ordering of tensor factors, whereas entangling Clifford transformations need at least an approximate proxy for the state they are meant to simplify.}

\paragraph{Conclusion.---} We have introduced a Hamiltonian-aware strategy for optimizing 2D-to-1D DMRG mappings. The extension and mass of the Hamiltonian's Pauli strings provide a natural operator-space language, while the SWAP-restricted search reduces to a coupling-weighted extension objective. The optimized layouts lower both the exact MPO bond dimension and the low-order operator entanglement relative to Snake and Hilbert orderings in the tested clean models, and they adapt automatically to spatially anisotropic couplings and to quenched bond disorder, the setting in which geometric layouts cannot distinguish realizations. In the disordered case the benefit does not come from a smaller exact MPO, whose size in fact grows with $\Delta$; it comes with lighter cuts \mc{(less coupling weight across them)} and a lower discarded weight. We \mc{have} also established an exact limitation: single-qubit Clifford gates cannot change any support-based objective. Entangling Clifford gates can overcome this operator-level limitation and further compress $\hat H$, but our CNOT test shows that such compression need not improve a fixed-sweep DMRG calculation because it may increase the complexity of the transformed ground-state representation. Our results therefore suggest that a useful optimization strategy should control both the Hamiltonian representation and the entanglement of the target state, rather than optimizing either in isolation.

\mc{This points to a two-stage scheme: first a Hamiltonian-aware permutation, then a shallow, symmetry-constrained Clifford circuit optimized with a joint objective that combines operator quantities (Pauli extension, MPO bond dimension, operator Schmidt spectra) with inexpensive state information from a low-$\chi$ MPS, such as the discarded weight, the entanglement spectrum, the mutual information, or the variational energy itself~\cite{Timsina2026}. Because Clifford conjugation acts exactly and efficiently on the binary symplectic representation, this search is cheap compared with the tensor-network optimization, and it can keep track of the observables of interest, which a circuit that simplifies $\hat H$ may delocalize. For disordered models the same logic applies to the layout itself: coupling magnitudes are a cheap but imperfect proxy for entanglement and are blind to signs and frustration (for $\pm J$ disorder they reduce to the geometric cost), so weights from a low-$\chi$ MPS, such as bond-resolved mutual information~\cite{dis-Barcza2011,Ali2021}, are a natural next step. So is the $J_1$--$J_2$ model with bond disorder~\cite{dis-Wu2019,dis-Shimokawa2025}, whose next-nearest-neighbor bonds carry little weight in the cost but contribute to the frustration. Quantitative links between Pauli-support diagnostics, operator Schmidt spectra and MPS truncation errors would turn the present empirical boundary into a predictive theory. The guiding principle is: use the Hamiltonian to choose the ordering, and use state information to choose the entangling Clifford transformation.}

\paragraph{Acknowledgments.---}
\mc{We thank Marcello Dalmonte for useful discussions. This work was partially funded by the QUASAR-FVG project, funded within the ``Piano Sviluppo e Coesione FVG''.}

\bibliography{biblio}
\bibliographystyle{apsrev4-2}

\clearpage
\onecolumngrid
\setcounter{figure}{0}
\renewcommand{\thefigure}{S\arabic{figure}}
\section*{Supplemental Material}
\begin{figure}[!htb]
    \centering
    \includegraphics[width=0.48\linewidth]{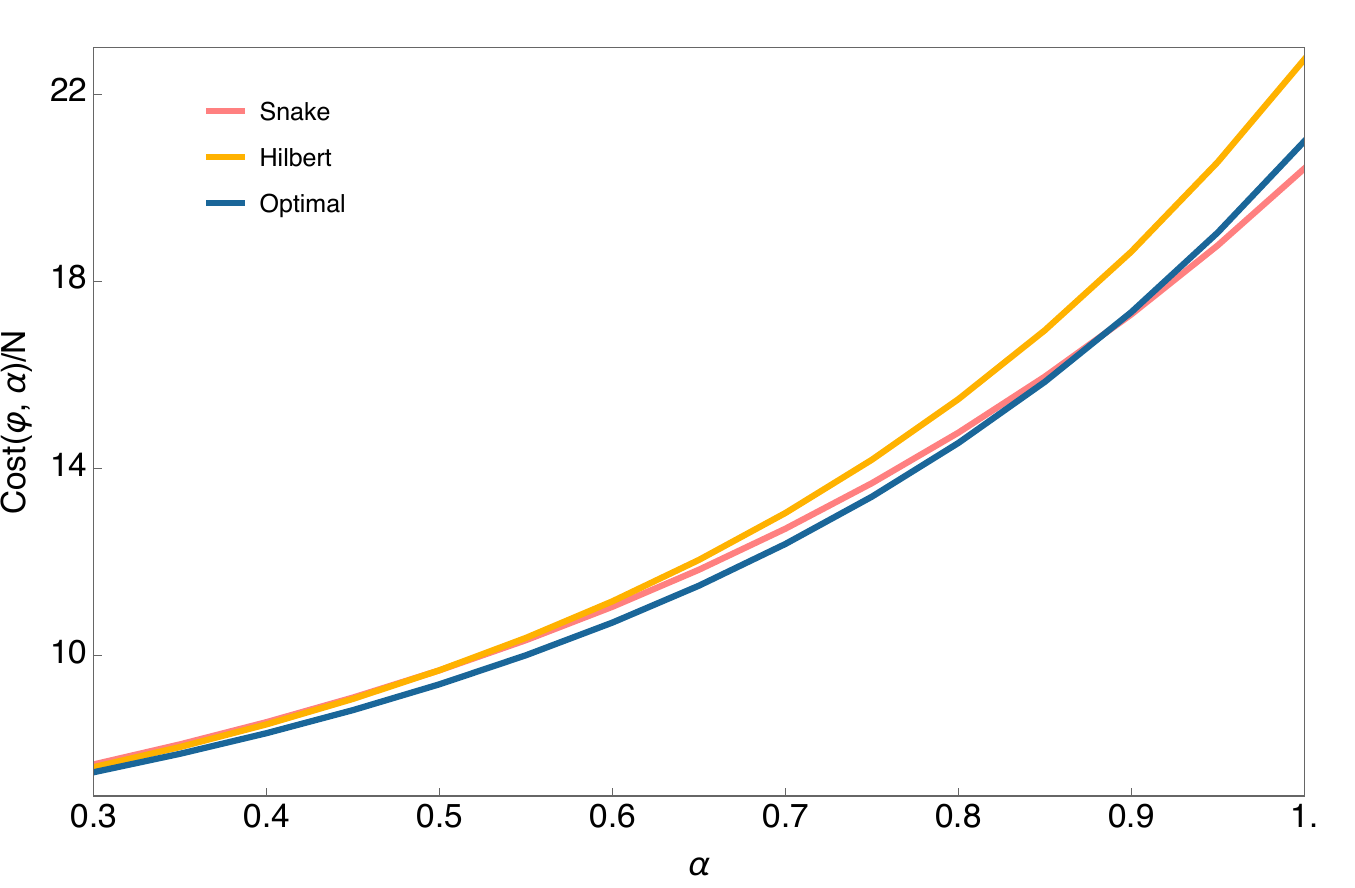}\hfill
    \includegraphics[width=0.48\linewidth]{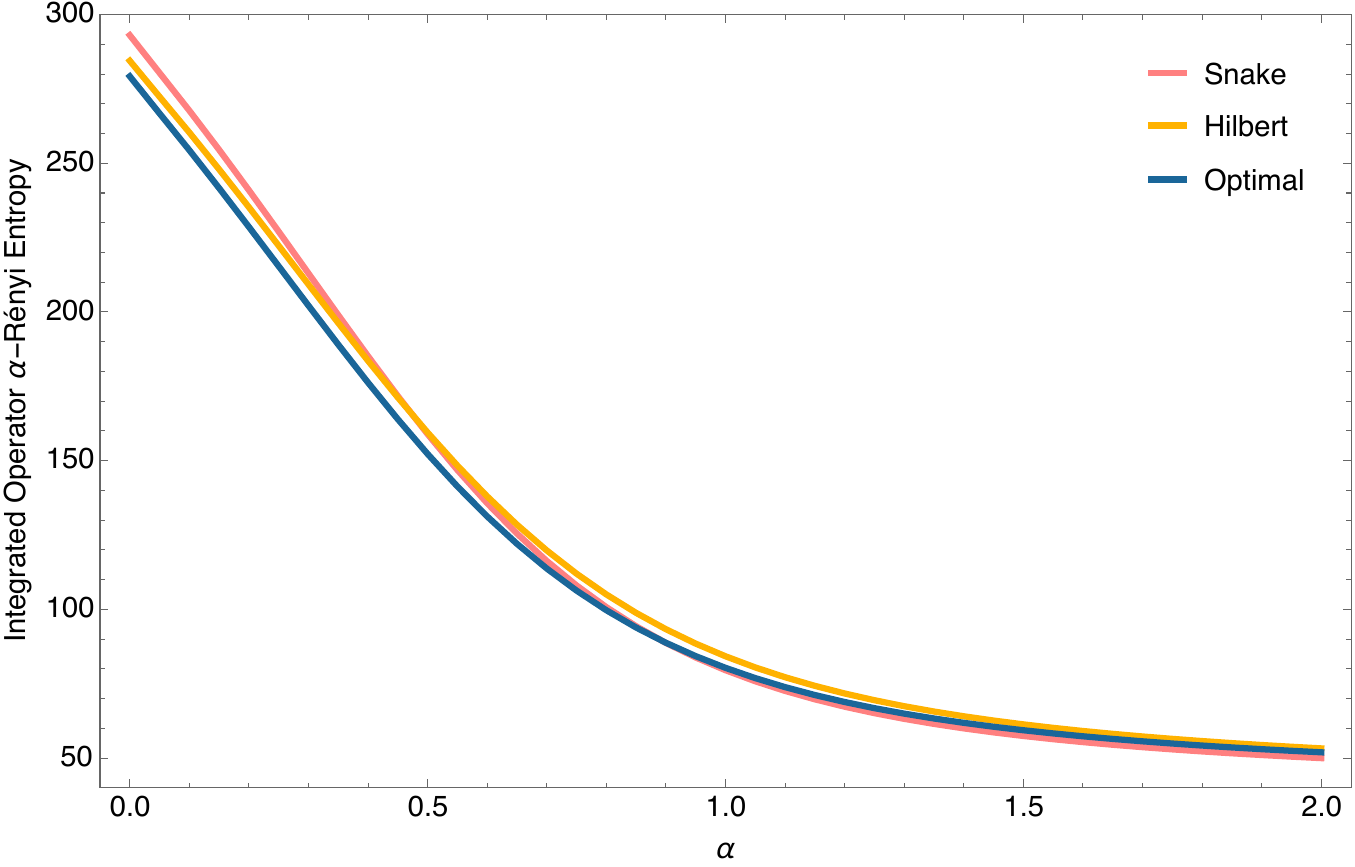}
    \caption{\mc{Clean square-lattice XXZ model of Figs.~\ref{fig:prob_extension} and~\ref{fig:mpo_bond_dimension} for the Snake, Hilbert and SWAP-optimized (``Optimal'') layouts. Left: extension cost $\mathcal C^{\mathrm{lay}}_\alpha/N$ versus the locality exponent $\alpha$. Right: integrated R\'enyi operator entropy versus the R\'enyi index ($n$ in the text, labeled $\alpha$ on the axis).}}
    \label{fig:s_clean}
\end{figure}

\begin{figure}[!htb]
    \centering
    \safefig[width=0.85\linewidth]{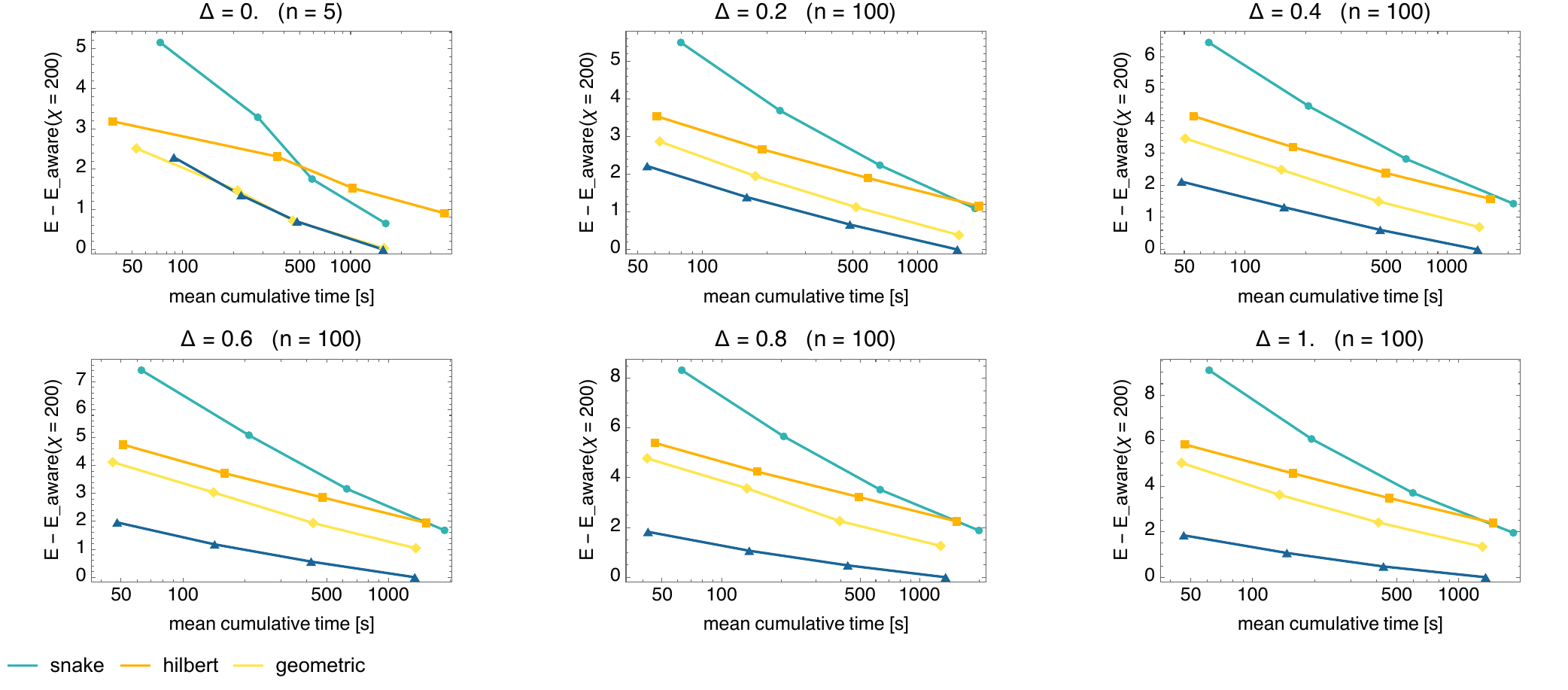}
    \caption{Mean energy relative to the aware layout at $\chi=200$ versus mean cumulative DMRG time (wall clock, 28 threads) at each disorder strength. The four points of each curve are $\chi=25,50,100,200$ from left to right. Energies are averaged over the same samples for all layouts ($n=100$; $n=5$ at $\Delta=0$).}
    \label{fig:pareto}
\end{figure}

\begin{figure}[!htb]
    \centering
    \safefig[width=0.85\linewidth]{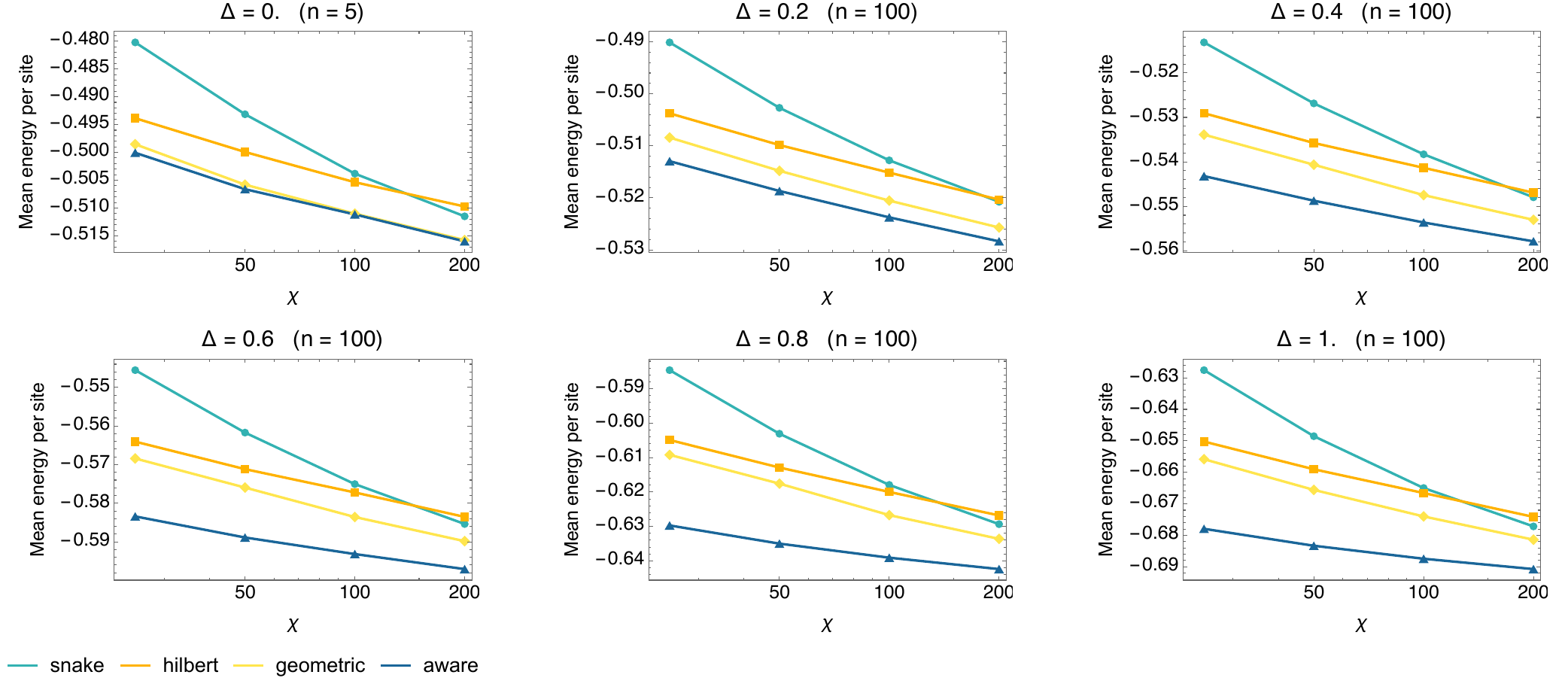}
    \caption{Mean energy per site versus $\chi$ for the four layouts at each disorder strength.}
    \label{fig:s_energy}
\end{figure}

\begin{figure}[!htb]
    \centering
    \safefig[width=0.85\linewidth]{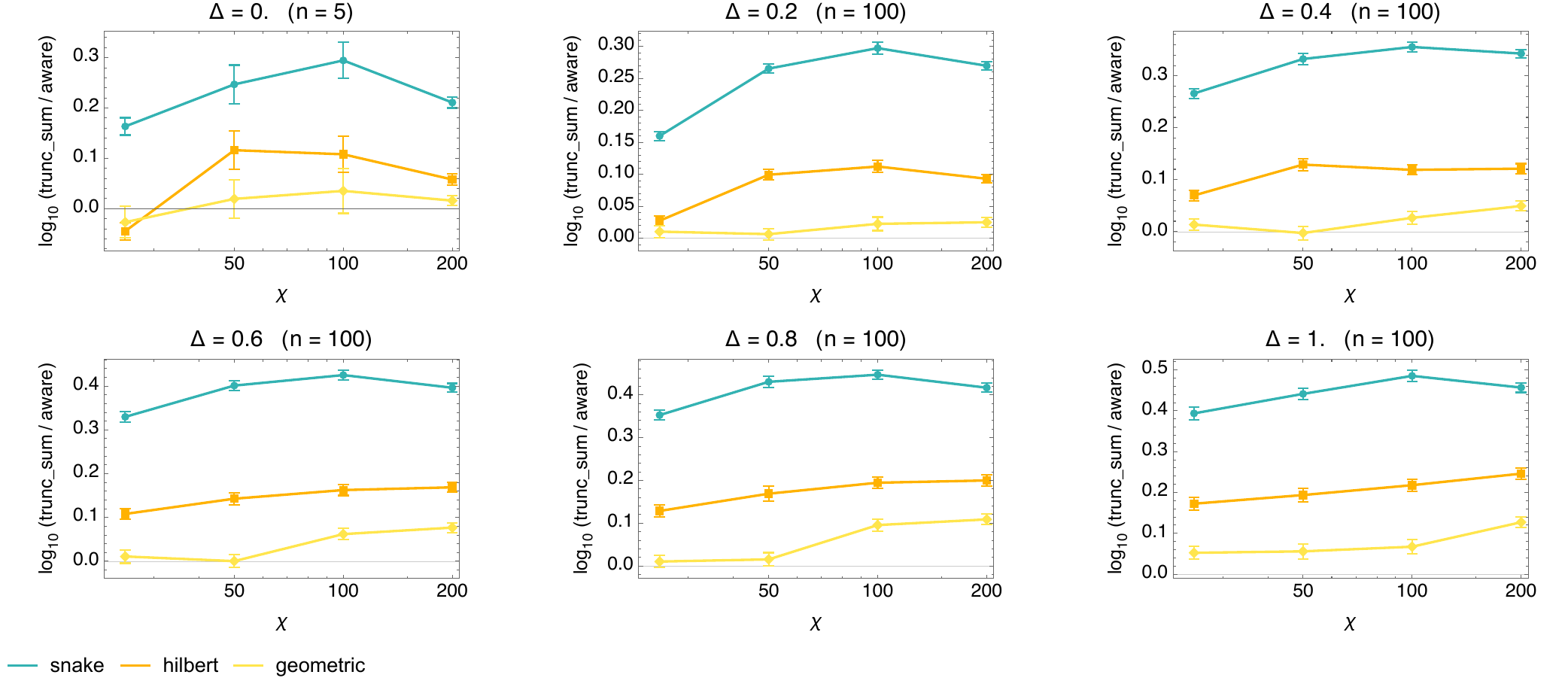}
    \caption{Paired $\log_{10}$ ratio of the integrated discarded weight of each baseline to that of the aware layout versus $\chi$. Positive values mean that the baseline truncates more.}
    \label{fig:s_truncratio}
\end{figure}

\begin{figure}[!htb]
    \centering
    \safefig[width=0.85\linewidth]{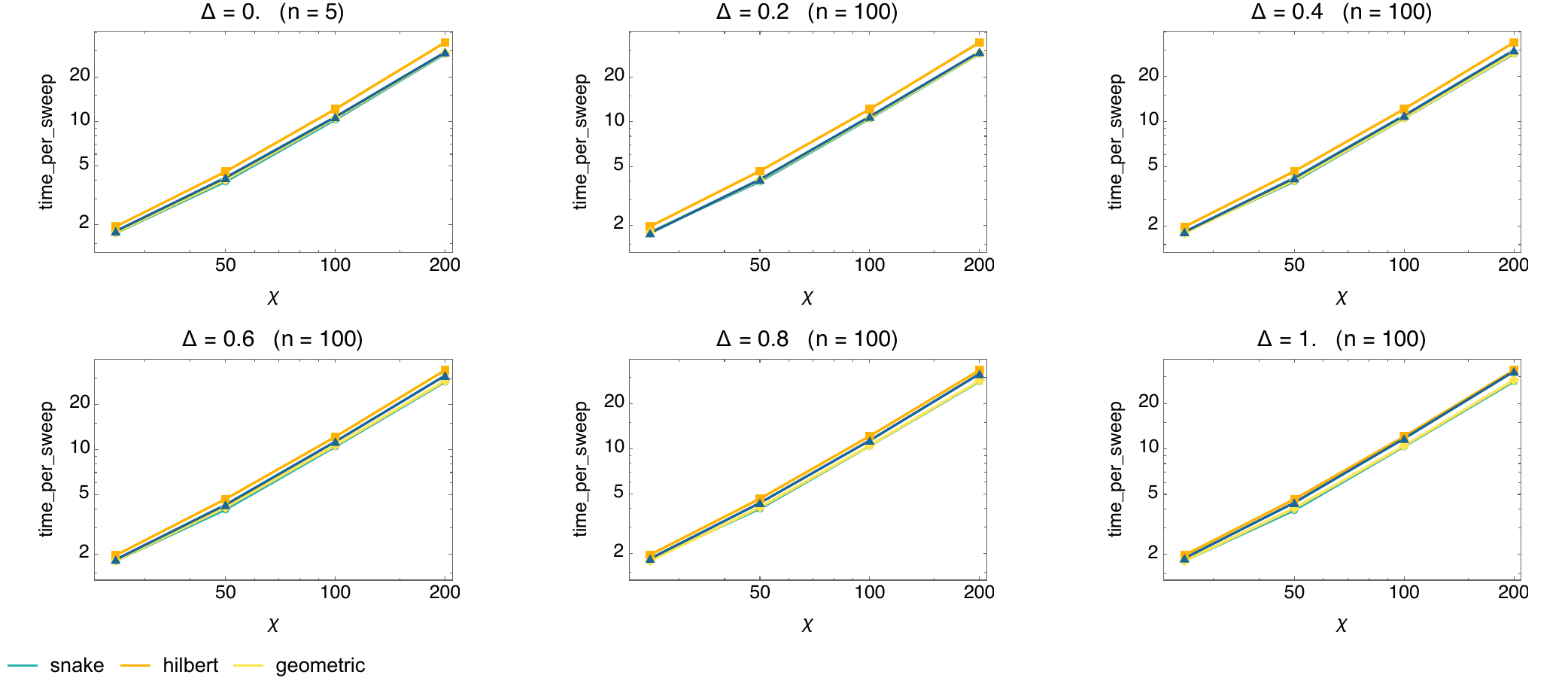}
    \caption{Mean time per sweep (seconds) versus $\chi$ at each disorder strength, for the four layouts.}
    \label{fig:s_tps}
\end{figure}

This Supplemental Material contains \mc{additional diagnostics for the clean square lattice (Fig.~\ref{fig:s_clean}),} the control calculation with spatial anisotropy and \mc{further} diagnostics of the disordered runs that support statements of the main text: the computing cost (Fig.~\ref{fig:pareto}), the convergence in $\chi$ (Fig.~\ref{fig:s_energy}), the discarded weight (Fig.~\ref{fig:s_truncratio}) and the time per sweep (Fig.~\ref{fig:s_tps}). Averages are over $100$ samples for $\Delta>0$ and over $5$ annealing seeds at $\Delta=0$, with the same Hamiltonian for the four layouts.

\mc{\textit{Clean square lattice: additional diagnostics (Fig.~\ref{fig:s_clean}).---}
For the clean model of Figs.~\ref{fig:prob_extension} and~\ref{fig:mpo_bond_dimension}, the left panel of Fig.~\ref{fig:s_clean} shows the extension cost $\mathcal C^{\mathrm{lay}}_\alpha/N$ of Eq.~\eqref{eq:layoutcost} as a function of the locality exponent $\alpha$. The SWAP-optimized layout has the lowest cost for $\alpha\lesssim0.85$, whereas close to $\alpha=1$ the Snake becomes marginally lower; the Hilbert curve has the highest cost for $\alpha\gtrsim0.5$. The right panel shows the integrated R\'enyi operator entropy as a function of the R\'enyi index: the SWAP-optimized layout is lowest for $n\lesssim0.85$, and at larger $n$ the curves cross, the Snake being lowest.}

\begin{figure}[!htb]
    \centering
    \includegraphics[width=0.75\linewidth]{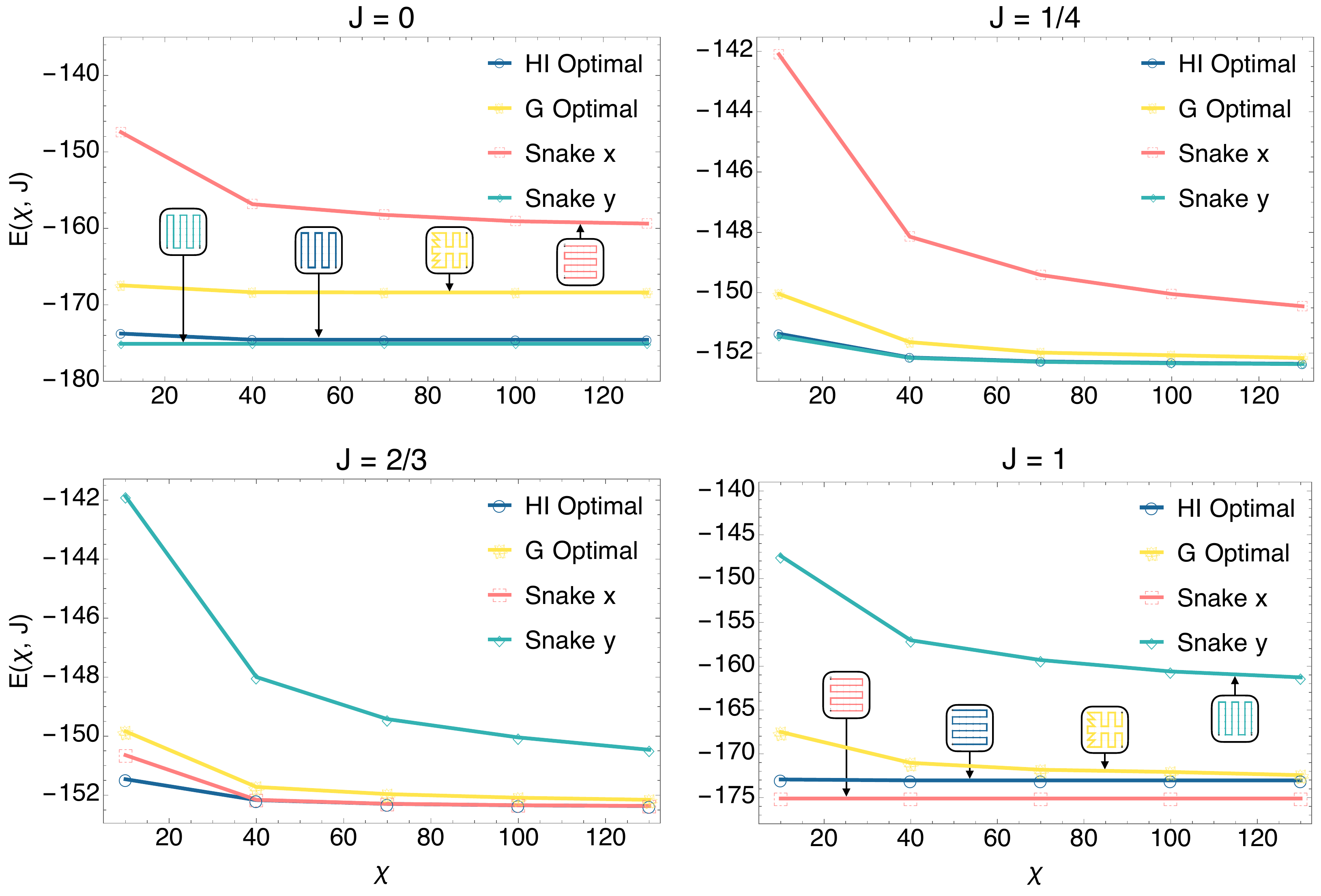}
    \caption{Ground-state energy versus MPS bond dimension $\chi$ for a $20\times20$ square-lattice XXZ model with spatially anisotropic couplings $J_x=J$ along horizontal bonds and $J_y=1-J$ along vertical bonds, comparing the different layouts at selected values of $J$\mc{: the SWAP-optimized layout (``HI Optimal''), the geometric layout of Ref.~\cite{Scardicchio2026} (``G Optimal''), and the Snake-$x$ and Snake-$y$ orderings. The insets sketch the corresponding layouts}.}
    \label{fig:anisotropy}
\end{figure}

\textit{A controlled test: spatial anisotropy.---}
To verify that the optimization responds to the Hamiltonian rather than only to the lattice geometry, we consider a case in which the correct behavior is known: a square-lattice XXZ model with $J_x=J$ along horizontal bonds and $J_y=1-J$ along vertical bonds, interpolating between two quasi-1D limits ($J=0,1$) through the isotropic point $J=1/2$ (Fig.~\ref{fig:anisotropy}). The SWAP-optimized layout is recomputed for each $J$. In the strongly anisotropic regimes, layouts aligned with the dominant coupling direction (Snake-$x$ or Snake-$y$) already perform reasonably well because the system is effectively one-dimensional, and near isotropy the advantage of either fixed orientation disappears. \mc{At intermediate anisotropy ($J=1/4$ and $2/3$) the SWAP-optimized layout (``HI Optimal'') gives the lowest variational energy, tied with the aligned Snake at large $\chi$ and below the geometric layout (``G Optimal'') at every $\chi$. In the limits $J=0$ and $1$ the aligned Snake, which then simply follows the decoupled chains, remains slightly lower (by about $0.4$ and $2$ in total energy, respectively), while the SWAP-optimized layout still lies below the geometric layout and far below the misaligned Snake. The optimizer thus recovers, without being told, the orientation that an informed choice would select.} We regard this example as a control rather than a result: the coupling pattern is uniform \mc{along} each bond direction, so an informed choice of orientation already captures much of the effect. The decisive test is a coupling pattern with no such regularity, which is the disordered case of the main text.

\textit{Energy against computing time (Fig.~\ref{fig:pareto}).---}
Each curve connects the four bond dimensions $\chi=25,50,100,200$ of one layout. The vertical axis is the energy relative to the aware layout at $\chi=200$ and the horizontal axis is the mean cumulative wall-clock time up to that stage. For every $\Delta\ge0.2$ the aware layout lies below the other three: at equal time it has the lower energy, and at equal energy it needs less time. This is the cost statement of the main text. For $\Delta\ge0.4$ the aware layout at $\chi=100$, which takes $22$ to $34\%$ of the time of a $\chi=200$ run, is below \mc{the Snake and Hilbert curves} at $\chi=200$\mc{, and below the geometric layout for $\Delta\ge0.6$ (at $\Delta=0.4$ the difference is a tie)}\mc{. At} $\Delta=1$ already $\chi=50$ is below all three with about $10\%$ of their time. At $\Delta=0$ the aware and the geometric curves coincide, as \mc{expected} for uniform couplings; the aware point at $\chi=25$ is shifted to later times because one of the five stages reached the sweep cap. For $\Delta\ge0.4$ the Snake and Hilbert curves cross between $\chi=100$ and $200$: the Hilbert curve is better at small $\chi$ and the Snake at large $\chi$.

\textit{Convergence in $\chi$ (Fig.~\ref{fig:s_energy}).---}
\mc{The figure shows} the mean energy per site of the four layouts against $\chi$. The curves approach each other from above as $\chi$ grows and are still decreasing at $\chi=200$, so the energies are not converged in $\chi$ in this range and all statements of the main text are made at fixed $\chi$. The differences between layouts discussed there are small compared with the energy scale: at $\chi=200$ they are at most about $2.4$ in total energy, that is $0.017$ per site, against $0.5$ to $0.7$ per site for the energy itself. This is why the main text uses paired differences.

\textit{Discarded weight (Fig.~\ref{fig:s_truncratio}).---}
\mc{The figure shows} the paired ratio, on a $\log_{10}$ scale, of the integrated discarded weight of each baseline to that of the aware layout, against $\chi$. Positive values mean that the baseline discards more. For $\chi\ge50$ and $\Delta\ge0.2$ the Snake discards about two to three times more weight than the aware layout and the Hilbert curve about $1.2$ to $1.8$ times more. The ratio against the geometric layout is close to one at small $\Delta$ and grows with $\Delta$ and $\chi$, up to about $1.3$ at $\Delta=1$ and $\chi=200$: the energy gain over the geometric layout is much larger than the reduction of the total discarded weight, which is the observation analyzed with the coupling content of the cuts in the main text. At $\Delta=0$ the ratio against the geometric layout is one within the statistics of the five realizations. The absolute integrated discarded weight is of order $10^{-2}$ at $\chi=200$, so the runs are heavily truncated.

\textit{Time per sweep (Fig.~\ref{fig:s_tps}).---}
\mc{The figure shows} the mean wall-clock time of one sweep against $\chi$, on logarithmic axes. The four layouts cost almost the same per sweep, the Hilbert curve being the most expensive, and the cost grows steeply with $\chi$. The larger exact MPO of the aware layout at large $\Delta$ (Fig.~\ref{fig:mpo}) therefore has only a small effect on the time per sweep, and the differences in the total time are mostly due to the number of sweeps: the Snake needs about $30$ to $45$ sweeps per stage and the other layouts about $20$ to $35$, and for $\chi\ge50$ the aware layout needs $6$ to $22$ fewer sweeps than the Snake. At $\Delta=0$ (five realizations) the Hilbert curve needs roughly twice as many sweeps as the aware layout for $\chi\ge50$. Only $29$ of the $8000$ stages of the disordered runs reached the cap of $100$ sweeps.

\end{document}